# Elastic Wireless Signal Generation for 6G Fiber-Wireless ISAC via Optical Comb-Enabled Carrier-Suppressed Modulation with Precoding-Assisted Direct Detection

**Xiaobo Zeng,[1,*] Jie Cao,[1] Siwei Chen,[1] Yue Li,[1] Ruonan Deng[2] and Wei Tang[3]**

*[1]Hunan Province Key Laboratory of Credible Intelligent Navigation and Positioning, Key Laboratory of Intelligent, Computing and Information Processing of Ministry of Education, National Center for Applied Mathematics in Hunan, Xiangtan University, Xiangtan, 411105, China.*
*[2]China Building Materials Inspection and Certification Group Hunan Co., Ltd., Changsha, 410036, China.*
*[3]Hunan Wise Communication Technology Co., Ltd., Changsha, 410205, China.*
**xiaobo.zeng@xtu.edu.cn*

**Abstract:** A cost-efficient elastic wireless signal generation scheme for 6G FiWi ISAC using an optical comb-enabled IMDD with carrier-suppressed modulation and digital pre-distortion is proposed, with effectiveness validation under antenna power, PD-ROP, wireless/optical-channel noise, wireless-channel length, and fiber length.

## 1. Introduction

Integrated sensing and communication (ISAC) has emerged as a core enabling technology for 6G mobile networks and has been identified as one of the six key usage scenarios by both the ITU and 3GPP [1-3]. Realizing this vision over wide geographical areas, however, hinges on fiber-wireless (FiWi) convergence, which underpins mobile fronthaul infrastructure. Although the vast, largely untapped millimeter-wave and sub-THz spectra render ISAC highly attractive, these frequency bands suffer from severe atmospheric attenuation and propagation loss. Thus, a massive densification of sensing-capable radio units (RUs) is necessitated, and these RUs must be interconnected with central units (CUs) via optical fiber links [4]. In time-varying wireless channels, the flexible configuration of spectrum, carrier frequency, and transmit power of wireless signals constitutes a critical requirement for 6G ISAC systems. To achieve elastic wireless signal generation, photonic techniques offer a cost-efficient solution capable of producing target wireless signals with ultra-broad and flat bandwidth characteristics. While coherent detection can extract the full complex envelope of the signal, its associated cost is prohibitive for the thousands of low-cost, sensing-capable RUs envisioned in 6G dense deployments. Direct detection serves as a scalable alternative that measures only the signal amplitude; however, it inherently cannot circumvent phase-doubling effects and modulator nonlinearities [5].

In this paper, we propose a cost-efficient elastic wireless signal generation scheme tailored for the 6G FiWi ISAC architecture. The proposed solution employs an optical frequency comb, an intensity modulator operating in carrier-suppressed modulation mode, a photodetector (PD), and digital pre-distortion (DPD) algorithms for both amplitude and phase compensation. The effects of the antenna launch power, the received optical power at the PD, the additive white Gaussian noise (AWGN) signal-to-noise ratios (SNRs) of both wireless and optical channels, the half-length of the wireless channel ($d$), and the standard single-mode fiber (SSMF) span length ($L$) on the signal groups of (1, 2) and (1, 4) are numerically analyzed. The simulation results demonstrate the effectiveness of the proposed elastic wireless signal generation approach for future 6G FiWi ISAC systems.

## 2. Principle

To realize a cost-efficient fiber-wireless convergence system for 6G, the intensity-modulation/direct-detection (IM/DD) architecture is adopted in this work. To support the functionality of ISAC, standards-compatible orthogonal frequency division multiplexing (OFDM) waveform schemes are employed. Fig. 1(a) illustrates the generation and demodulation processes of OFDM-based ISAC waveform. In radar-processing stage, target range is encoded in echo delay. After serial-to-parallel conversion and cyclic-prefix (CP) removal of the echo, the received signal matrix is obtained. A range–Doppler (RD) radar image can be generated through discrete-frequency-domain pulse compression. Specifically, after forming the Hadamard-product matrix, a discrete Fourier transform (DFT) is performed along the frequency dimension, and multiple signal classification (MUSIC) algorithm is applied to estimate the target velocity.

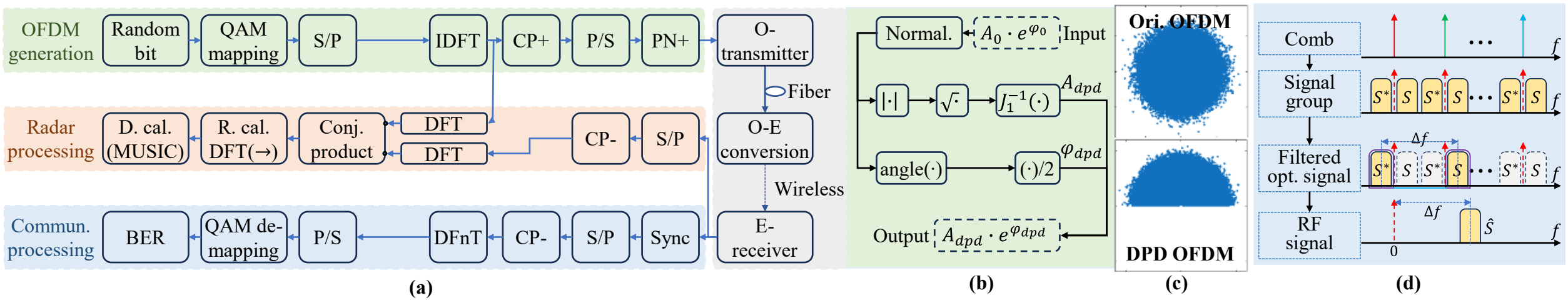

Fig. 1. (a) OFDM waveform generation scheme and the receiving signal processing schemes of the communication and sensing functions. (b) Algorithm flow of digital pre-distortion for the amplitude and phase of OFMD waveform. (c) Constellations of OFDM signals before and after the digital pre-distortion. (d) Diagram of elastic wireless signal generation based on optical comb using optical filtering.

To ensure that the signal recovered after optical-to-electrical conversion by the PD in the IM/DD architecture retains the desired OFDM structure and is suitable for ISAC over wireless channels, DPD is employed, as shown in Fig. 1(b). For a conventional IM/DD architecture, the generated RF current can be expressed as

$$i_{RF} = 1/2 \cdot R \cdot J_1^2(\kappa)\cos[2\pi f_s t + 2\varphi(t)] \tag{1}$$

$$\text{with } \kappa = \pi V_{drive} A(t)/V_\pi \tag{2}$$

where $J_1(\cdot)$ denotes the first-order Bessel function of the first kind. $f_s$ denotes the center frequency of the original signal. $V_{drive}$ and $V_\pi$ denote drive voltage and half-wave voltage of Mach–Zehnder modulator (MZM), respectively. $R$ denotes PD responsivity. In addition, $A(t)$ and $\varphi(t)$ represent the amplitude and phase of original OFDM signal, which are mapped onto the modulation amplitude $J_1^2(\kappa)$ and phase term $2\varphi(t)$, respectively. Owing to the square-law characteristic of PD detection, the generated RF signal exhibits a doubled phase term $2\varphi(t)$ and a frequency-doubled component at $2f_s$ relative to the original signal. Therefore, the pre-distorted OFDM signal can be expressed as

$$A_{dpd}(t) \cdot e^{\varphi_{dpd}(t)} = J_1^{-1}(\sqrt{A(t)}) \cdot e^{\varphi(t)/2} \tag{3}$$

where $J_1^{-1}(\cdot)$ denotes the inverse function of $J_1(\cdot)$. In practical implementations, this inverse mapping can be realized using rational-function approximation or a lookup table to reduce computational complexity. The constellations of the OFDM signals before and after DPD are shown in Fig. 1(c). For MZM-based intensity modulation, the pre-distorted OFDM signal must be real-valued and upconverted. Accordingly, the signal center frequency is converted from $f_s$ to $f_s'$, where $f_s' > B_s/2$ and $f_s' = f_{RF}/2$. $B_s$ and $f_{RF}$ denote the signal bandwidth and the center frequency of the generated RF signal, respectively. Consequently, after MZM modulation, the desired signal $S$ and its complex conjugate $S^*$ are located on opposite sides of the optical carrier. By employing an optical frequency comb as the optical carrier multiple ($S$, $S^*$) pairs can be generated simultaneously in the optical domain, as shown in Fig. 1(d). A flexible optical filter can then select different combinations of $S$ and $S^*$ to synthesize elastic wireless signals with tunable center frequencies, which is critical for 6G ISAC systems operating over time-varying wireless channels.

## 3. Simulation Setup and Results Analysis

The simulation setup shown in Fig. 2(a) models a cost-efficient fiber-wireless convergence system based on an IM/DD with external modulation. The optical link operates in C-band SSMF, while the wireless link with one obstacle is modeled as a free-space propagation channel corrupted by AWGN. An ideal wireless receiver comprising an RF local oscillator and a mixer is adopted in the simulation. The digital-to-analog converter (DAC) and analog-to-digital converter (ADC) are modeled as ideal quantizers with an effective number of bits (ENOB) of 6 [6]. The optical source is a two-tone optical comb with a nominal linewidth of 100 kHz and a relative intensity noise of −150 dBc/Hz.

For the digital signal processing (DSP) at the transmitter (Tx-DSP), depicted in Fig. 2(b), a randomly generated bit sequence is mapped into 16-ary quadrature amplitude modulation (16-QAM) symbols with the length of $2^{18}$. After serial-to-parallel conversion, a 1024-point inverse fast Fourier transform (IFFT) is applied for OFDM modulation. The signal is then up-sampled to 2 samples per symbol ($sps$) and shaped by a root-raised-cosine (RRC) filter with a roll-off factor of 0.01, producing a 5-Gbaud OFDM signal with a bandwidth of 5.05 GHz. Subsequently, an amplitude- and phase-domain DPD model is applied to pre-distort the OFDM signal. Resampling and up-conversion are then performed to center the signal at 5.125 GHz with a bandwidth of 10 GHz. After optimized clipping and quantization, the resulting digital signal is loaded into the DAC to drive a Mach–Zehnder modulator (MZM)-based intensity modulator with a half-wave voltage of $V_{\pi}$=4V. The MZM is biased at the null point to suppress the optical carrier. After transmission over the fiber, the optical signal is filtered in the optical domain to extract the desired signal $S$ and its complex conjugate $S^*$. A variable optical attenuator (VOA) is employed to control the received optical power (ROP) of the target signal. The signal is then detected by a PD, filtered in the electrical domain, and radiated into the wireless channel through an ideal antenna. For the communication-function receiver DSP (C-Rx-DSP), shown in Fig. 2(c), the down-conversion, matched filtering, resampling, frame synchronization, least-mean-square-based equalization, and OFDM demodulation are performed. The SNR and BER are calculated to evaluate the communication performance. For the sensing-function receiver DSP (S-Rx-DSP), shown in Fig. 2(d), the down-conversion, matched filtering, resampling, OFDM demodulation, and the radar processing described above are applied.

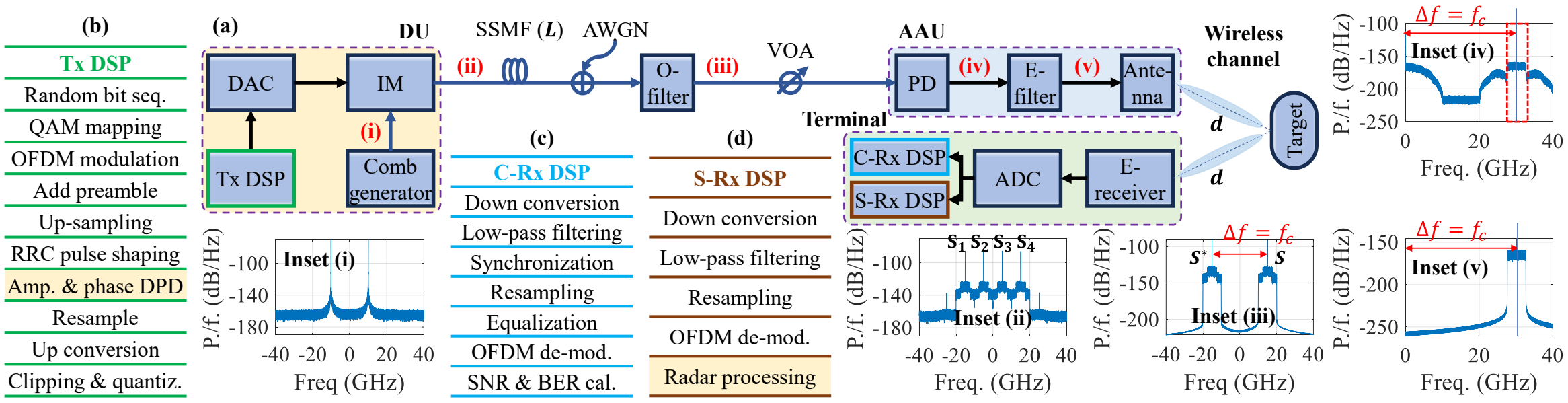

Fig. 2. (a) Simulation setup for the fiber-wireless integrated system with integrated sensing and communications, and with the (b) Tx DSP, (c)/(d) C-Rx DSP for communication and S-Rx DSP for sensing. Inset (i)~(v) illustrate the spectra of signals of (i)~(v) along the fiber-wireless system.

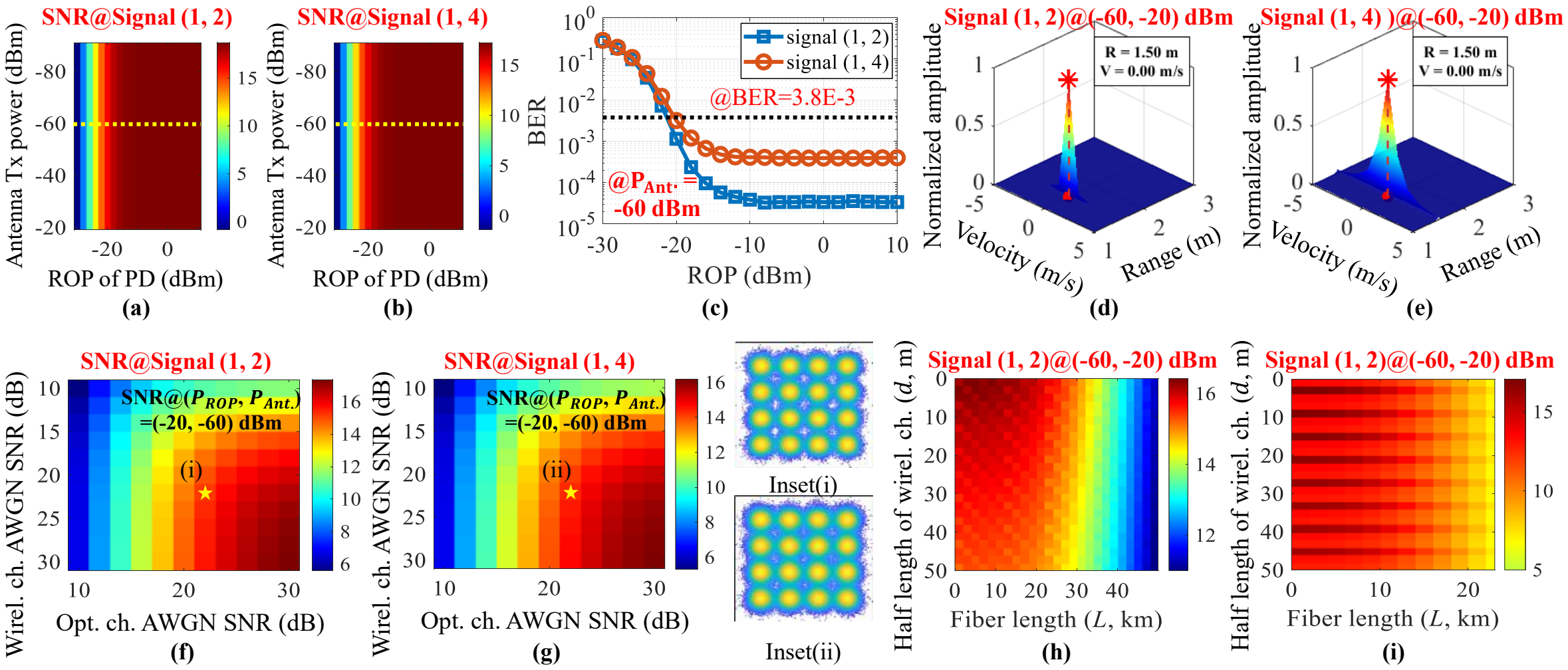

Fig. 3. (a)/(b) Recovered SNR versus the launch power of antenna and the received optical power of PD for signal combinations of (1, 2) and (1, 4), respectively with $L$=10 km and $d$=1.5 m. (c) Measured BER versus the received optical power of PD for signal groups of (1, 2) and (1, 4), respectively, with the antenna Tx power of -60 dBm, $L$=10 km and $d$=1.5 m. (d)/(e) Range-Doppler radar image of the fiber-wireless ISAC for signal groups of (1, 2) and (1, 4), respectively. (f)/(g) Recovered SNR versus the AWGN SNRs of wireless and optical channels for signal groups of (1, 2) and (1, 4), respectively. Inset (i) and (ii) illustrate the constellations of recovered signals with the groups of (1, 2) and (1, 4) shown in (f) and (g), respectively. (h)/(i) Recovered SNR versus the half-length of wireless channel ($d$) and the fiber length ($L$).

In the simulation, the modulated optical signal shown in inset (ii) of Fig. 2 can be expressed as ($S_1$, $S_2$, $S_3$, $S_4$)=($S$, $S^*$, $S$, $S^*$). Therefore, elastic wireless signals with different center frequencies can be generated by grouping ($S_1$, $S_2$) and ($S_1$, $S_4$), which are denoted as signal (1, 2) and signal (1, 4), respectively. Figs. 4(a) and 4(b) show the recovered SNR versus the antenna launch power and the received optical power at the PD, respectively, for the two signal combinations, (1, 2) and (1, 4), with a fiber length of $L$=10 km and a wireless-channel half-length of $d$=1.5 m. At an antenna launch power of −60 dBm and a BER threshold of 3.8E−3, signals (1, 2) and (1, 4) achieve comparable sensitivities. Owing to fiber dispersion, signal (1, 2) exhibits a lower BER floor, as shown in Fig. 3(c). The range–Doppler radar images of the fiber-wireless ISAC system for the (1, 2) and (1, 4) signal groups are presented in Figs. 3(d) and 3(e), respectively, demonstrating that the proposed elastic wireless signals are effective for both sensing and communication. Furthermore, the effects of the AWGN SNRs of the wireless and optical channels, the wireless-channel half-length $d$, and the fiber length $L$ on signals (1, 2) and (1, 4) are analyzed in Figs. 3(f)–3(i), respectively. In addition, fiber dispersion in C-band SSMF link and the delay tolerance of wireless link warrant further investigation.

## 4. Conclusions

This paper proposes a cost-efficient elastic wireless signal generation scheme for 6G FiWi ISAC system. The proposed scheme is based on an optical comb, an intensity modulator, a PD, and DPD algorithms. Comprehensive numerical results demonstrate the effectiveness of the proposed scheme for FiWi ISAC systems.

## 5. Acknowledgements

This work was supported in part by the Key R&D Program of Hunan Province (2026QK3038), Natural Science Foundation of Hunan Province (2026JJ60507), Scientific Research Fund of Hunan Provincial Education Department (25C0062), Doctoral Research Startup Foundation of Xiangtan University (24QDZ32), Hunan Training Program of Innovation and Entrepreneurship for Undergraduates (S202510530288, S202510530298, S202610530332, S202610530292).

## 6. References

[1] A. Ghosh et al., “A unified future …,” JSTE, 2025.
[2] ITU-R Internal Document, ITU-R M.2160-0, 2023.
[3] 3GPP TR 22.837 V19.0.0, “Feasibility …,” Jun. 2023.
[4] X. Zeng, et al., “EDA-RoF…, OECC, 2026.
[5] C. Qin, et al., “Comparison …,” OE, 2016.
[6] M8194A. [Online]. Available: www.keysight.com.